\documentclass[aps,prb,twocolumn,groupedaddress, nofootinbib]{revtex4-2}

\usepackage{amsmath,amsfonts,amsbsy,amssymb}
\usepackage{graphicx}
\usepackage{indentfirst}
\usepackage{mathtools}
\usepackage{framed}
\usepackage{xcolor}

\newcommand{\fsl}[1]{\ensuremath{\mathrlap{\not{\phantom{#1}}}#1}}

\newcommand{\nn}{\nonumber}

\def\be{\begin{equation}}
\def\ee{\end{equation}}
\def\bse{\begin{subequations}}
\def\ese{\end{subequations}}

\def\bs{\boldsymbol}

\begin{document}

\title{Hyperbolic  Quantum Hall Effect  and Lowest Landau Level Geometry}

\author{Kazuki Hasebe}

\affiliation{National Institute of Technology, Sendai College,  Ayashi, Sendai, 989-3128, Japan \\
Email: khasebe@sendai-nct.ac.jp}

\vspace{0.5cm}

\date{\today}

\begin{abstract}

Based on the noncompact Hopf map, we develop a systematic formulation of the quantum Hall effect on a hyperboloid. We derive a holomorphic expression of the lowest Landau level eigenstates in terms of  the noncompact Hopf spinor and construct hyperbolic counterparts of the Laughlin–Haldane, Moore–Read, and supersymmetric many-body wavefunctions. The corresponding pseudopotential Hamiltonian and the operators for  fractionally charged excitations are presented. A relativistic hyperbolic Landau model is explored as well.  
Using the lowest Landau level eigenstates, we  show that the quantum geometric tensor encodes the geometry of the Bloch hyperboloid. In the lowest Landau level, the  hyperboloid  coordinates are identified as  spinor-derivative operators satisfying  the noncommutative algebra of  a fuzzy hyperboloid. 
We also  explicitly derive the  matrix coordinates of the fuzzy hyperboloid.  Our results  demonstrate the applicability of the quantum matrix geometry framework to noncompact manifolds.

\end{abstract}

\maketitle

\section{Introduction}

Non-Euclidean geometry with negative curvature, pioneered by Bolyai and Lobachevsky about two centuries ago, has been of fundamental interest in both mathematics and physics. An archetypal example is hyperbolic space, which  is intimately related to  the geometry of Minkowski spacetime   in special relativity. In recent decades, the significance of hyperbolic geometry has been widely recognized in various areas of modern physics, including AdS/CFT holography \cite{Maldacena1998, Witten1998, Ryu:2006bv}, the multiscale entanglement renormalization ansatz \cite{Swingle2012, EvenblyVidal2011, Evenbly2017}, hyperbolic surface codes \cite{GuthLubotzky2014, BreuckmannTerhal2016, BreuckmannEtAl2017}, and squeezed states in quantum optics \cite{Hasebe:2019ibg, Hasebe:2020owe}. Quantized versions of hyperboloids have also been developed over the past few decades. Noncommutative (NC) hyperbolic geometries naturally arise in the context of string theory \cite{Ho:2000br, Ho:2001as, Bak:2002rq}, and  a mathematical framework for fuzzy hyperboloids in various dimensions was systematically explored in \cite{Hasebe:2012mz, Hasebe:2009ek}. Such  fuzzy hyperboloid geometries relate the  quantum Hall effect (QHE) and twistor theory \cite{Hasebe:2009vs} and also serve as  underlying geometries  in recent matrix model approaches to emergent gravity \cite{Steinacker:2016vgf, Sperling:2018xrm, Stern:2018wud, Steinacker:2023zrb}. 
  However, most of these studies have focused on theoretical developments rather than experimental realizations.
  
This situation has been changing in recent years. Advances in contemporary experimental techniques have made it possible to explore spaces of negative curvature in real systems. 
In particular, topological phases on hyperbolic lattices have been intensively studied both theoretically and experimentally over the past few years \cite{Kollar:2019ngc, Yu:2020aac, Stegmaier:2021chz, Chen:2023nzk, Tummuru:2023wuq, Maciejko:2020rad, Ikeda:2021jew, Liu:2022laf, Zhang2022HyperbolicTopology, Sun:2024rxr, Yuan:2024ybo, He:2024imq, He2025, Chen2025DynamicTransfer, Chen2026Hyperbolic}.\footnote{Hyperbolic (Hopf) geometry has also found applications in non-Hermitian physics, particularly in non-Hermitian topological insulator models \cite{Sato:2011yw, Esaki:2011pxj}, and in the recently proposed symplectic Hopf insulator \cite{Tesfaye:2026bpw}. Open hyperbolic equal-frequency contours have also been investigated in the context of hyperbolic metamaterials \cite{Lu2026OpenEFC}.} How negative curvature affects the properties of topological quantum liquids is an intriguing question. 
While recent studies have revealed topological phases on hyperbolic lattices, a systematic formulation of QH states on continuous hyperbolic spaces and the associated geometry of the lowest Landau level  (LLL) remain to be fully explored.  
Such a formulation may provide an analytically tractable model of a topological quantum liquid on a negatively curved space,  complementary  to lattice-based analyses. 

Studies of Landau models and QHEs on spaces of negative curvature have a fairly long history. 
 Models on the Poincar\'e upper half-plane and  Poincar\'e disc  were studied in \cite{Comtet:1986ki} and  \cite{Dunne:1991cs, Jellal:2005ud, Daoud:2006ng}, respectively.   For studies on negatively curved  Riemann surfaces of higher genus, one may refer to  \cite{Iengo:1993cs, Klevtsov:2017fwn, Can:2014awa, Can:2014ota}. 
In earlier works \cite{Hasebe-2008-1, Hasebe:2009vs}, the author also investigated Landau models on a hyperboloid  using nonunitary finite-dimensional representations. However, the wavefunctions associated with these representations are not normalizable on the hyperboloid. 
In this paper, we develop an $SU(1,1)$ group-theoretical formulation of the hyperbolic QHE based on the noncompact Hopf map and normalizable states of an infinite-dimensional representation, which extends Haldane's geometric formulation \cite{Haldane-1983} to the hyperboloid ($R/2=-1$).  Together with the planar ($R/2=0$) \cite{Laughlin:1983fy}
and spherical ($R/2=+1$) \cite{Haldane-1983} formulations,
the present work completes the geometric description of
the QHE on all three simply connected two-dimensional
space forms of constant Gaussian curvature.
 We employ hyperbolic polar coordinates to facilitate a direct comparison with the spherical system \cite{Haldane-1983} 
 and  an extension to the relativistic Landau model.

  Another main goal of this paper is to explore noncompact quantum geometry and quantum matrix geometry on an equal
footing through the hyperbolic LLL. Noncommutative geometries (NCGs) associated with the Landau levels on compact spaces 
  have been extensively investigated for more than two decades \cite{Zhang-Hu-2001, Karabali-Nair-2002, Hasebe-Kimura-2003, Nair-Daemi-2004, Karabali-Nair-2006, Daoud:2006kr, Hasebe-2014-1, Hasebe-2014-2, Balli:2014pqa, Hasebe-2017-1, Ishiki-Matsumoto-Muraki-2018, Adachi-Ishiki-Matsumoto-Saito-2020, Adachi-Ishiki-Kanno-2022}.\footnote{A recent Lie–Poisson algebra approach  to fuzzy spheres can be found in Refs.\cite{Gohara:2025zfh, Sako:2026sey}. }
   The author has utilized Landau models to generate  quantum matrix geometries \cite{Hasebe-2023-1, Hasebe-2016} and derived  fuzzy geometries of two-, three-, and four-spheres in arbitrary LLs  \cite{Hasebe-2016, Hasebe-2017, Hasebe-2020, Hasebe-2021}.  This method has been successfully applied to derive new quantum Nambu geometry solutions of a matrix model \cite{Hasebe-2023-1} and to construct deformed matrix geometries \cite{Hasebe-2025}.   Recently, this scheme has been further applied to  supermatrix geometry \cite{Hasebe:2026meg}. 
  However,   noncompact counterparts of quantum matrix geometry remain relatively unexplored. 
  The same is true of quantum geometry (see \cite{Bengtsson:2017}, for instance). For noncompact groups such as $SU(1,1)$, unitary representations are infinite-dimensional, whereas finite-dimensional representations are nonunitary. The latter can be formulated in terms of  indefinite inner products, which are also relevant to quantum geometry in non-Hermitian systems, a topic of increasing interest in condensed matter physics \cite{Zhang:2018hzn, Zhu:2021ruu, Ye:2023sos, Huang:2025ese, Montag:2025ujb, Arkhipov:2026iuq}. We investigate the quantum geometries associated with both finite- and infinite-dimensional representations in the hyperbolic LLL.

 This paper is organized as follows. In Sec.\ref{sec:nchopfqgt}, we introduce the noncompact (first) Hopf map and derive the associated quantum geometric tensor  for an indefinite inner product. Sec.\ref{sec:hyperlll} reviews the Landau model on a hyperboloid and introduces  the infinitely degenerate LLL eigenstates and spinor-derivative operators. In Sec.\ref{sec:hyperqhe}, we present a hyperbolic formulation of the QHE. The quantum geometric tensor and quantum matrix geometry in the hyperbolic LLL are explored in Sec.\ref{sec:hyperqeo}

\section{The noncompact Hopf map and quantum geometric tensor for non-Hermitian system}\label{sec:nchopfqgt}

\begin{figure}[tbph]
\center
\includegraphics*[width=70mm]{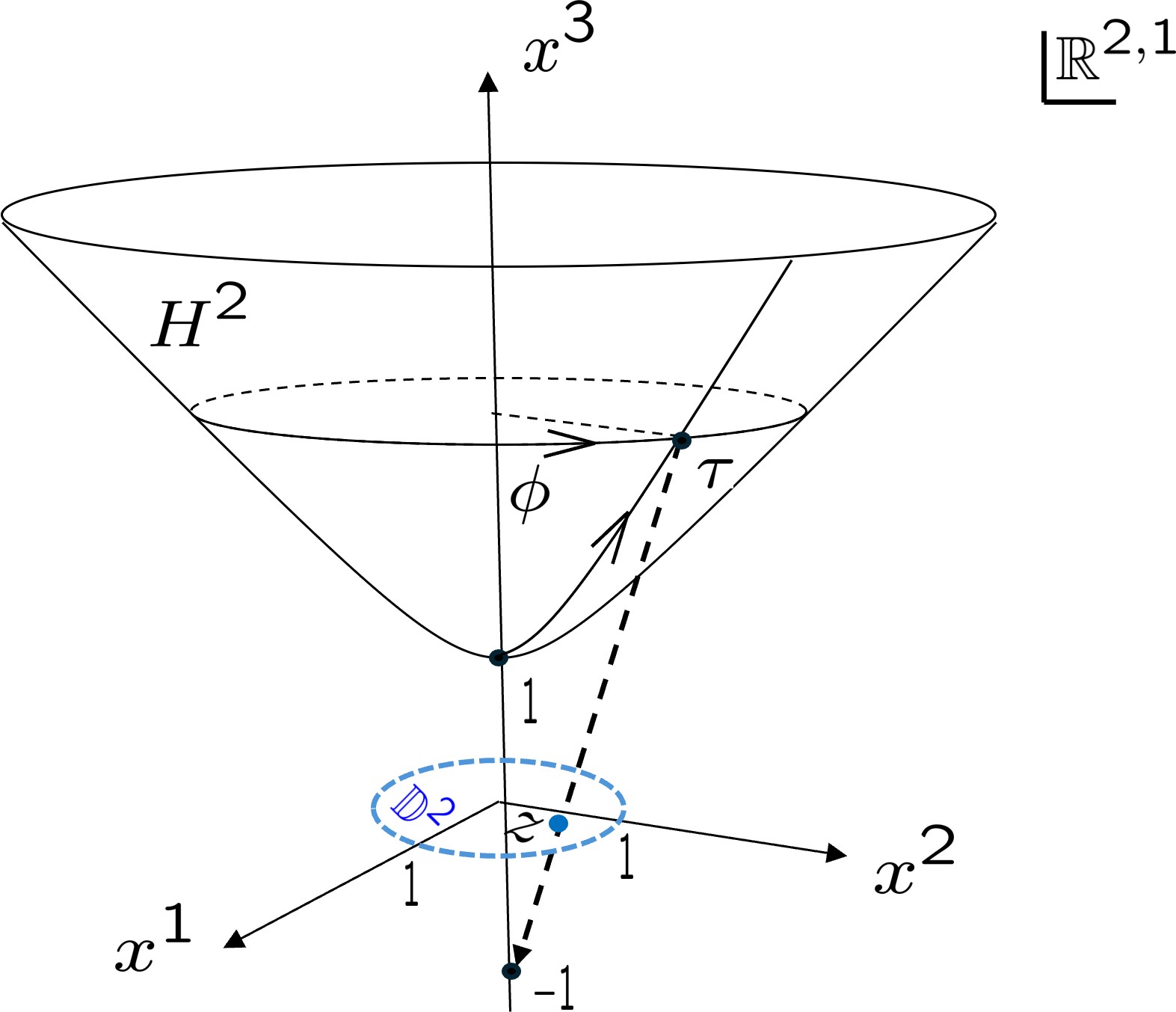}
\caption{Hyperboloid $H^2$ and the hyperbolic polar coordinates (\ref{paramexs}). $\mathbb{D}^2$ denotes the Poincar\'e disc and  $z$ ($0\le |z| <1$) represents its complex coordinate.   }
\label{h2.fig}
\end{figure}

The two-sheeted hyperboloid $H^2$ is introduced as 
\be
\eta_{ij}x^i x^j=-x^1x^1-x^2x^2+x^3x^3=1, 
\ee
where 
\be
\eta_{ij}=\text{diag}(-, -, +). 
\ee
We consider the upper sheet ($x^3>0$) and  parameterize $x^i$ as 
\be
x^1=\sinh\tau \cos\phi, ~~~x^2=\sinh\tau \sin\phi, ~~~x^3=\cosh\tau , \label{paramexs}
\ee
where $0\le \phi <2\pi$ and $0 \le \tau <\infty$ (Fig.\ref{h2.fig}).   
The metric on $H^2$  is expressed as 
\begin{align}
ds^2&=-\eta_{ij}dx^i dx^j ={dx^1}dx^1+{dx^2}dx^2-{dx^3}dx^3 \nn\\
&= d\tau^2 +\sinh^2\tau d\phi^2.  \label{meth2}
\end{align}
While the embedding space $\mathbb{R}^{2,1}$ has a metric of indefinite signature, the intrinsic metric on $H^2$ is positive definite.

\subsection{The noncompact Hopf map}

The noncompact Hopf map is given by (see \cite{Hasebe:2009ek, Hasebe:2012mz} and references therein)
\be
H^{2,1}~\overset{S^1}{\longrightarrow}~~H^{2}. \label{nocompt1} 
\ee
Here,  $H^{p, q}$ is defined by
$\sum_{i=1}^p x^i x^i -\sum_{j=1}^{q+1}x^{p+j}x^{p+j}=-1$.\footnote{$H^{p}:=H^{p,0}$ and $S^{q}:=H^{0, q}$.}  
With the two-component complex spinor $\psi$ subject to 
\be
\psi^{\dagger}\kappa\psi=1, ~~~\kappa:=\begin{pmatrix}
1 & 0 \\
0 & -1
\end{pmatrix}, 
 \label{normanonherspinor}
\ee
the noncompact Hopf map (\ref{nocompt1}) is explicitly realized as 
\be
\psi=\begin{pmatrix}
u \\
v
\end{pmatrix}~~~\rightarrow~~x^i=\psi^{\dagger}\kappa \tau^i \psi. \label{expnchopf}
\ee
Here,  $\kappa$ specifies the signature of the spinor space of the noncompact Hopf map, and  
$\tau^i$ denote a non-Hermitian matrix realization of the $SU(1,1)$ generators:\footnote{
We also note that the $SU(1,1)$ non-Hermitian matrices satisfy the pseudo-Hermiticity condition\cite{Hasebe:2009ek}: 
\be
{\tau^i}^{\dagger} =\kappa\tau^i\kappa, 
\ee
which is the underlying symmetry of the $SU(1,1)$ non-Hermitian Su-Schrieffer-Heeger model \cite{Esaki:2011pxj, Sato:2011yw}. 
}
\be
\tau^i=\{i\sigma^2, -i\sigma^1, \sigma^3\}=\{\begin{pmatrix}
0 & 1 \\
-1 & 0 
\end{pmatrix}, \begin{pmatrix}
0 & -i \\
-i & 0 
\end{pmatrix}, \begin{pmatrix}
1 & 0 \\
0 & -1 
\end{pmatrix} \}, \label{deftau}
\ee
which satisfy
\be
[\tau^i, \tau^j]=-2i\epsilon^{ijk}\tau_k, 
\ee
where $\epsilon^{ijk}$ is the Levi-Civita symbol $\epsilon^{ijk}$ with  
$\epsilon^{123}=1$. 
The condition (\ref{normanonherspinor}) implies that $\psi$ parametrizes  $H^{2,1}$, and the $U(1)$ phase cancels out  in the  map (\ref{expnchopf}), leaving the $x^i$ as the coordinates of $H^2\simeq H^{2,1}/U(1)$.  Indeed, the $x^i$ defined in (\ref{expnchopf}) automatically satisfy the condition of $H^2$:   
\be
\eta_{ij}x^i x^j=(\psi^{\dagger}\kappa \psi)^2=1. \label{ncrelhopf}
\ee
Up to an overall phase, the noncompact Hopf spinor  can be expressed  as  
\be
\begin{pmatrix}
u \\
v
\end{pmatrix} = \begin{pmatrix}
  \cosh(\frac{\tau}{2}) \\
   \sinh(\frac{\tau}{2}) ~e^{i\phi}
\end{pmatrix} = 
\frac{1}{\sqrt{2(x^3+1)}} 
\begin{pmatrix}
x^3+1 \\
x^1+ix^2
\end{pmatrix}. \label{nondiracgaspino}
\ee
This choice of the $U(1)$ phase is referred to as the Dirac gauge. 

\subsection{Quantum geometric tensor for the $SU(1,1)$ nonunitary representation}

From the noncompact Hopf spinor (\ref{nondiracgaspino}), the hyperbolic monopole gauge field (in the Dirac gauge) is derived as  \cite{Hasebe:2009ek}
\be
A=id\psi^{\dagger} \kappa\psi=-i\psi^{\dagger}\kappa d\psi =-\frac{1}{2}(\cosh \tau -1)d\phi. \label{simgauge}
\ee
The corresponding field strength is 
\be
B=-dA =\frac{1}{2}\sinh \tau d\tau \wedge d\phi. 
\ee
The quantum geometric tensor is introduced as 
\begin{align}
\chi_{\mu\nu}&=
-(\partial_{\mu}\psi^{\dagger}+iA_{\mu}\psi^{\dagger})\kappa (\partial_{\nu}\psi-iA_{\nu}\psi)\nn\\
&=-\partial_{\mu}\psi^{\dagger}\kappa \partial_{\nu}\psi +A_{\mu}A_{\nu}~~~~(\mu, \nu=\tau, \phi) \label{geotennon}
\end{align}
where  
\be
(A_{\tau}, A_{\phi})=(0, -\frac{1}{2}(\cosh\tau -1)). 
\ee
This coincides with the form of the quantum geometric tensor  \cite{Provost:1980nc} in pseudo-Hermitian systems  \cite{Sato:2011yw, Zhang:2018hzn, Zhu:2021ruu, Ye:2023sos}.  
We adopted the sign opposite to that of  the normalization (\ref{normanonherspinor}) to define the quantum geometric tensor. 
Note that in the definition (\ref{geotennon}), the spinor space metric $\kappa$ enters. 
The metric is given by the symmetric part of $\chi_{\mu\nu}$: 
\be
g_{\mu\nu} =\frac{1}{2}(\chi_{\mu\nu}+ \chi_{\nu\mu}) =\frac{1}{4}\text{diag}(1, \sinh^2\tau), \label{simme}
\ee
and the Berry curvature is the antisymmetric part\footnote{By treating the coordinates as parameters, we find that 
(\ref{simme}) and (\ref{simpfie}) describe the quantum geometry 
of a non-Hermitian $SU(1,1)$ Su-Schrieffer-Heeger model 
\cite{Esaki:2011pxj, Sato:2011yw}.}   
\be
F_{\mu\nu} =-i(\chi_{\mu\nu}-\chi_{\nu\mu}) =\frac{1}{2}\epsilon_{\mu\nu}\sinh\tau. \label{simpfie}
\ee
We generalize the above discussion to a $(2g+1)$-component spinor constructed from  the  fully symmetric tensor product of the noncompact Hopf spinor: 
\be
\psi_p:=\sqrt{\begin{pmatrix}
2g \\
p
\end{pmatrix}}~u^{2g-p} v^{p} ~~~~(p=0, 1,2,\cdots, 2g).  \label{psipdef}
\ee
Here, $g=1/2, 1, 3/2, 2, \cdots$. The special case $g=1/2$ corresponds to $(\psi_0, \psi_1)=(u, v)$.  The spinor   (\ref{psipdef}) is formally equivalent to the LLL eigenstates on the Haldane sphere \cite{Haldane-1983} when $u$ and $v$ are replaced by the components of the original Hopf spinor,  $\cos(\frac{\theta}{2})$ and $\sin(\frac{\theta}{2}) e^{i\phi}$, respectively.   
With the split-signature matrix 
\be
(\kappa_{(g)})_{pq}=(-1)^{p}\delta_{pq},   \label{splitsigmat}
\ee
(\ref{psipdef}) satisfies 
\be
\sum_{p,q=0}^{2g}\psi^{*}_p(\kappa_{(g)})_{pq}\psi_q=1,~~\sum_{p, q=0}^{2g} \psi^*_p (\kappa_{(g)} \tau^i_{(g)})_{p q} \psi_q=2g x^i. \label{condgenhopf}
\ee
The first equation in (\ref{condgenhopf}) represents a normalization condition and  
the second equation is a generalization of (\ref{expnchopf}).    
Here, $\tau_{(g)}^{i}$ are a non-Hermitian $(2g+1)\times (2g+1)$ matrix representation of the $SU(1,1)$ generators\footnote{The matrices (\ref{genespintau}) also satisfy the pseudo-Hermiticity condition with (\ref{splitsigmat}): 
\be
{\tau^i_{(g)}}^{\dagger}=\kappa_{(g)} \tau_{(g)}^i \kappa_{(g)}.
\ee
} 
\be
\tau_{(g)}^{i}:=\{i\sigma_{(g)}^2, -i\sigma_{(g)}^1, \sigma_{(g)}^3\},  \label{genespintau}
\ee
where $\sigma^i_{(g)}$ denote  generalized $SU(2)$ Pauli matrices in the spin-$g$ representation. (For $g=1/2$, they  reduce to the ordinary Pauli matrices.)  The $(2g+1)$-component spinor made of $\psi_q$ satisfies 
\be
\eta_{ij}x^i\sum_{q=0}^{2g} (\tau^j_{(g)})_{pq}\psi_q =2g \psi_p, 
\ee
and realizes a pseudospin coherent state on the Bloch
hyperboloid  in a finite-dimensional representation \cite{Hasebe:2019ibg, Hasebe:2020owe}. 
The corresponding Berry connection  is  derived as  
\be
A
=-i \sum_{p,q=0}^{2g}\psi^*_p (\kappa_{(g)})_{pq}d\psi_q =-g(\cosh\tau-1)d\phi. \label{genegaugef}
\ee
From  (\ref{psipdef}), 
we obtain the metric and the field strength 
as
\be
g_{\mu\nu}=\frac{g}{2}\text{diag}(1, \sinh^2\tau),~~~F_{\mu\nu}=g\epsilon_{\mu\nu}\sinh\tau. \label{nonhermigengf}
\ee
Then, the magnetic field is introduced as 
\be
B:=F_{\tau\phi} d\tau\wedge d\phi =g\sinh\tau d\tau \wedge d\phi. \label{magfg}
\ee
 Equations (\ref{genegaugef}) and (\ref{magfg}) indicate that  $A$ points in the negative azimuthal  direction and  $B$ is perpendicular to the surface of the hyperboloid. They coincide with  those  of the  hyperbolic monopole  \cite{Dunne:1991cs}. 
 The metric and  curvature obtained above are identified with those of the Bloch hyperboloid.\footnote{For the original Bloch (hyper)spheres, see \cite{Hasebe-2024-1}.}  

\section{The hyperbolic Landau levels and LLL eigenstates}\label{sec:hyperlll}

In this section, we revisit the Landau problem on a hyperboloid \cite{Dunne:1991cs, Hasebe-2008-1}. 
Besides rederiving  known results in  hyperbolic polar coordinates and the embedding  coordinates of $\mathbb{R}^{2,1}$, we introduce the hyperbolic edth operators and construct the LLL eigenstates and the spinor-derivative operators. 

\subsection{Hyperbolic Landau Model}

In $\mathbb{R}^{2,1}$, the Landau Hamiltonian 
is given by 
\begin{align}
H
&=\frac{1}{2M}\eta^{ij}D_iD_j \nn\\
&=-\frac{1}{2M}({D_x}^2+{D_y}^2)+\frac{1}{2M}{D_z}^2\nn\\
&=\frac{1}{2M}(\frac{\partial^2}{\partial r^2} +\frac{2}{r}\frac{\partial}{\partial r} )-\frac{1}{2Mr^2}\eta_{ij}\Lambda^i\Lambda^j. \label{r21ham}
\end{align}
Here, the covariant derivatives and covariant angular momentum operators are 
\be
D_i=\partial_i +iA_i,~~~\Lambda^i=i\epsilon^{ijk}x_j D_k, 
\ee
where $A_i$ denote the  hyperbolic monopole gauge field:
\be
A_i=g\frac{1}{r(x^3+r)}\epsilon_{ij3}x^j,~~~B^i=-\epsilon^{ijk}\partial_j A_k =g\frac{1}{r^3}x^i,
\ee
with 
\be
r^2:=\eta_{ij}x^ix^j=-x^1x^1-x^2x^2+x^3x^3. 
\ee
The magnetic field $B^i=g\frac{1}{r^3}x^i$ is perpendicular to the hyperboloid $(\eta_{ij}x^i x^j=1)$ in the sense 
$\eta_{ij}B^i dx^j =0.$ 
Due to the hyperbolic signature, the singularity of the hyperbolic monopole at $r=0$ corresponds to the surface of a light-cone 
$x^1x^1+x^2x^2=x^3x^3$, rather than the origin. 
From (\ref{r21ham}), the Landau Hamiltonian on the hyperboloid $(r=1)$ is obtained as  
\begin{align}
H&=-\frac{1}{2M}\eta_{ij}\Lambda^i \Lambda^j\nn\\
&=-\frac{1}{2M}\biggl(\frac{1}{\sinh \tau}\partial_{\tau}(\sinh\tau \partial_{\tau})+
\frac{1}{\sinh^2\tau}(\partial_{\phi}+iA_{\phi})^2 \biggr),  \label{hyperlandauham}
\end{align}
where $A_{\phi}=-g(\cosh\tau-1)$  (\ref{genegaugef}). 
The covariant derivatives on $H^2$ are constructed as 
\be
D_{\mu} =\partial_{\mu}+iA_{\mu}
\ee
or 
\be
D_{\tau}=\partial_{\tau}, ~~~~D_{\phi}=\partial_{\phi}+iA_{\phi} =\partial_{\phi}-ig(\cosh\tau-1). 
\ee 
The $SU(1,1)$ hyperbolic angular momentum operators are constructed as  
\be
K^i=\Lambda^i+r^2 B^i=\Lambda^i +g\frac{1}{r}x^i, \label{lambl}
\ee
which are explicitly given by 
\be
K^i =i\epsilon^{ijk}x_j\frac{\partial}{\partial x^k}+g\frac{1}{x^3+r} (x^i+\eta^{i3}r). \label{concisereki}
\ee
It is straightforward to verify that (\ref{concisereki}) satisfy the $SU(1,1)$ algebra:  
\be
[K^i, K^j]=-i\epsilon^{ijk}K_k \label{su11albasic}
\ee
and commute with the Hamiltonian (\ref{hyperlandauham}): 
\be
[K^i, H]=0. 
\ee
This implies that the system respects the $SU(1,1)$ symmetry and the $SU(1,1)$ angular momenta are conserved quantities. The   $\Lambda^i$ and $B^i$ transform as  vectors under the $SU(1,1)$ rotations generated by  $K^i$:    
\be
[K^i, \Lambda^j] =-i\epsilon^{ijk}\Lambda_k, ~~~~[K^i, B^j] =-i\epsilon^{ijk}B_k.
\ee
The hyperbolic Laplacian can be expressed as 
\be
\eta_{ij}K^iK^j
=\eta_{ij}\Lambda^i\Lambda^j+g^2, 
\ee
so (\ref{hyperlandauham}) is written  as 
\be
H=-\frac{1}{2M}(\eta_{ij}K^i K^j -g^2). \label{hyperllha}
\ee
From (\ref{hyperllha}), we can readily derive the hyperbolic LLs as   
\begin{align}
E_N&=-\frac{1}{2M}(k(k-1)-g^2)\nn\\
&=\frac{1}{2M}(g(2N+1)-N(N+1)) ~<~ \frac{1}{2M}(\frac{1}{4}+g^2), \label{enerleveh2}
\end{align}
where the $SU(1, 1)$ Casimir eigenvalues were used: 
\be
\eta_{ij}K^iK^j=k(k-1)~~~~(k\ge 1).
\ee 
In (\ref{enerleveh2}), we made the substitution     
\be
k=g-N \label{nrkdef}
\ee
with 
\be
N=0, 1, 2, \cdots <g-\frac{1}{2}. \label{hyperlldiscr}
\ee
The Landau levels (\ref{enerleveh2}) were previously derived    in \cite{Comtet:1984mm, Comtet:1986ki, inahama2003essential} using different methods. 
We choose the $D^+$-series for the eigenstates of the hyperbolic LLs, for which $k=1, 3/2, 2, 5/2, \cdots$.  From (\ref{nrkdef}),  $g$ then takes the values  
\be
g=1, 3/2, 2, 5/2, \cdots. \label{ragesg}
\ee
In the spherical case, the monopole charge is quantized by the Dirac quantization condition, while in the hyperbolic case, the space is noncompact and the monopole charge is not generally quantized. Note, however, here $g$ is quantized by the choice of the discrete series $D^+$ of the $SU(1,1)$ group.  
 In the planar, spherical, hyperbolic cases, with Gaussian  curvature $R/2=0, 1, -1$, the energy eigenvalues are expressed in a unified fashion, 
\be
E_N=\frac{1}{M}(g(N+\frac{1}{2})+\frac{R}{4}N(N+1)). \label{enells}
\ee
The first term in (\ref{enells}) represents the common LLs and the second term accounts for the curvature-induced correction.  
The Landau-level spacing decreases for higher LLs in the hyperbolic case, whereas it increases in the spherical case. 
For the hyperbolic system, $E \ge \frac{1}{2M}(\frac{1}{4}+g^2)$ is the continuous spectrum associated with the  principal series.\footnote{
The noncompact hyperbolic space $H^2$ is the universal cover of compact hyperbolic surfaces of genus $\geq 2$, which share the same local geometry as $H^2$. 
However, unlike on $H^2$, no continuous energy spectrum arises on compact hyperbolic surfaces owing to their compactness.   
} 
In the zero-field limit, the discrete Landau levels disappear, leaving only the continuum spectrum of  unbound states.   
This implies that at $g=0$ the LL eigenstates do not reduce to  the free-particle states on $H^2$ unlike the $S^2$ case.    Recall that, for the Landau problem on $S^2$, it  exhibits only discrete  LLs, and even without the magnetic field the spectrum of  spherical harmonics is discrete, because $S^2$ is compact. For $\mathbb{R}^2$, when the magnetic field is turned on, the plane-wave  spectrum becomes a  discrete set of  LLs.    
Introducing the magnetic field, the low energy particles are confined to  cyclotron motion and form  LLs. Meanwhile, on a hyperboloid, particles with sufficiently high energies cannot execute closed cyclotron orbits in the magnetic field. Consequently, only a finite number of discrete LLs exist, above which the energy spectrum is continuous.

\subsection{Lowest Landau level eigenstates and spinor-derivative operators}

\begin{figure}[tbph]
\center
\includegraphics*[width=80mm]{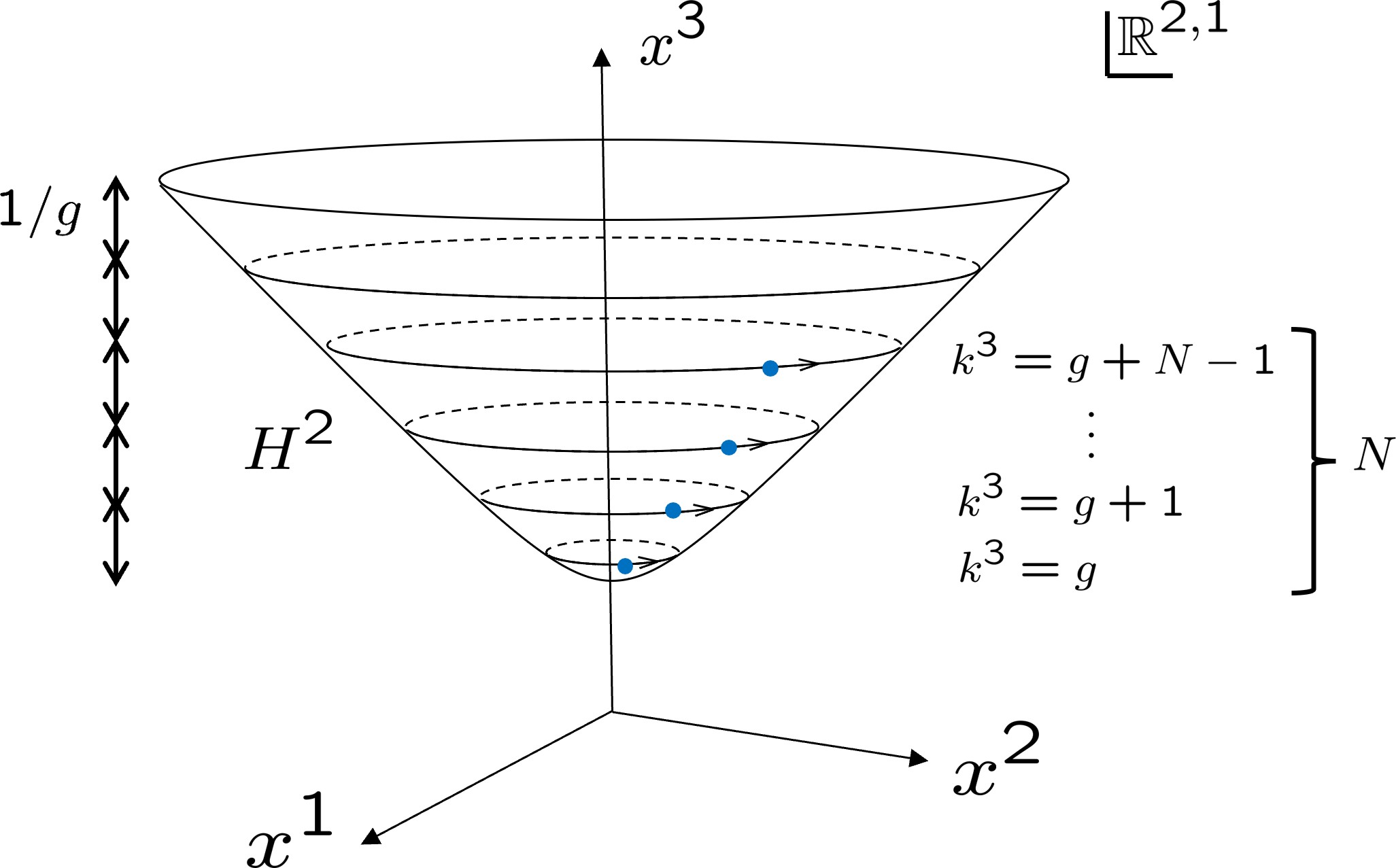}
\caption{The LLL eigenstates are filled from the bottom of the upper sheet of the hyperboloid. The eigenvalues of $K^3$ and the peaks of the LLL wavefunctions are related as $k^3=gx^3$. We will revisit this structure in the context of NCG in Sec.\ref{subsec:hyperncg}.   }
\label{fillh2.fig}
\end{figure}

Extending the analysis of the spherical Landau model \cite{Hasebe-2016}, we  construct   the hyperbolic edth operators (the  ladder operators of the  LLs) as $\eth_{\pm}^{(g)}=e^{\mp i\phi} (e_1^{~\tau}D_{\tau} \mp ie_2^{~\phi}D_{\phi})$ (see Appendix \ref{appendix:cartanqua} for the zweibein $e_m^{~~\mu}$):\footnote{
Eq.(\ref{edthops}) and the covariant momentum operators in \cite{Can:2014ota}  are related as 
\begin{align}
&\bar{\Pi}~ (=-i\bar{\partial}-\bar{A} )=-i\frac{\cosh({\tau})+1}{2}~ \eth_-^{(g)}, \nn\\
&{\Pi}~ (=-i{\partial}-{A}) =-i\frac{\cosh(\tau)+1}{2}~\eth_+^{(g)}.
\end{align}
} 
\begin{align}
\eth_{\pm}^{(g)} &:= e^{\mp i\phi} (D_{\tau}\mp i\frac{1}{\sinh\tau}D_{\phi}) \nn\\
&=e^{\mp i\phi}\biggl(\partial_{\tau} \mp g \tanh (\frac{\tau}{2})\mp i \frac{1}{\sinh\tau} \partial_{\phi} \biggr). \label{edthops}
\end{align}
The LLL condition is imposed as   
\be
\eth_-^{(g)} \phi_p(\tau, \phi)=0, \label{edthlll0}
\ee
which is a first-order differential equation easy to solve.   
Up to a normalization factor, the LLL ($N=0$) wavefunctions are derived as\footnote{Equation (\ref{lllonprop}) is consistent with the previous results \cite{Daoud:2006ng, Can:2014ota}.}  
\be
\phi_p(\tau, \phi)=\biggl(\frac{1}{\cosh(\frac{\tau}{2})}\biggr)^{2g}\tanh^p (\frac{\tau}{2})\cdot e^{ip\phi}. \label{lllonprop}
\ee
If $p$ is a negative integer, due to the factor $\sinh^{-|p|}(\frac{\tau}{2})$ in (\ref{lllonprop}), the wave function is  divergent at $\tau=0$ and non-normalizable on $H^2$.  Hence,  $p$ must be restricted to non-negative integers: 
\be
p=0,1,2,\cdots . 
\ee
With its  normalization fixed, the LLL wavefunction (\ref{lllonprop}) is expressed as
\be 
Y_p^{(g)} 
=(-1)^p \sqrt{\frac{(2g+p-1)!}{4\pi p! (2g-2)!}} ~u^{-2g-p}v^{p}~~~~~(p=0,1,2,\cdots).  \label{lllonepawa}
\ee
These satisfy  the orthonormality condition:  
\be 
\int_0^{2\pi} d\phi\int_0^{\infty} d\tau\sinh\tau ~{Y_{p}^{(g)}}^* Y_{q}^{(g)} =\delta_{pq}.
\ee 
The peaks of the probability  $|Y_{p}^{(g)}|^2$ 
are at $x^3=1+\frac{p}{g}$ with uniform spacing $\Delta x^3=\frac{1}{g}$, and thus  
the LLL states encircle the hyperboloid at those latitudes (Fig.\ref{fillh2.fig}).   
Equation (\ref{lllonepawa}) implies that  the LLL wavefunctions consist of holomorphic homogeneous functions of negative degree $-2g$ in the components of the noncompact Hopf spinor. In contrast, the LLL basis states in the spherical case  \cite{Haldane-1983, Hasebe-2010} consist of  holomorphic homogeneous polynomials  of degree $2g$ in  the components of the Hopf spinor and $p$ has the upper bound (see (\ref{psipdef})). One may notice the asymmetry between  $u$ and $v$ in (\ref{lllonepawa}). 
 This is because  $v$ behaves   $\sim \tau$ around $\tau \sim 0$, and consequently a function with a negative power of $v$ yields a singularity at zero and the resulting wavefunction cannot be normalized on $H^2$.

The ladder operators are constructed as  
\be
K_{\pm} =-K^1\mp i K^2, 
\label{defladdersu11}
\ee
which satisfy 
\be
[K_+, K_-]=-2K_3, ~~~[K_3, K_{\pm}] =\pm K_{\pm}. \label{kpmalg}
\ee
From  (\ref{concisereki}), the ladder operators are expressed as  
\begin{align}
&K_+ =e^{i\phi} (\partial_{\tau}+i\frac{1}{\tanh \tau}\partial_{\phi} -g\tanh (\frac{\tau}{2})), \nn\\
&K_- =-e^{-i\phi} (\partial_{\tau}-i\frac{1}{\tanh \tau}\partial_{\phi} +g\tanh (\frac{\tau}{2})), \nn\\
&K_3=-i{\partial}_{\phi}+g. \label{ladderopexang}
\end{align}
It is straightforward to check that the operators  (\ref{ladderopexang}) satisfy (\ref{kpmalg}) and  act on  the LLL eigenstates (\ref{lllonepawa}) as 
\begin{align}
&K_+ Y_p^{(g)}=\sqrt{(p+1)(2g+p)}~Y_{p+1}^{(g)},\nn \\
&K_- Y_p^{(g)} =\sqrt{p(2g+p-1)}~Y_{p-1}^{(g)}, \nn\\
&K_3 Y_p^{(g)} =(g+p)~Y_p^{(g)}, \label{formulaladder}
\end{align}
which imply that the LLL eigenstates form an irreducible representation of $SU(1,1)$ (see also Appendix \ref{appendix:su11laddergene}). In terms of the $K^{i}$, (\ref{formulaladder}) is recast into\footnote{For the multicomponent noncompact Hopf spinors (\ref{psipdef}), the spinor-derivative operators act as 
\be
K^i \psi_p =-\frac{1}{2}(\tau^i_{(g)})_{ pq}\psi_q, ~~~K\psi_p=-g\psi_p ~~~~(p=0,1,2,\cdots, 2g), 
\ee
which implies that the multicomponent Hopf spinors form a nonunitary representation of the LLL.}  
\be
K^iY_p^{(g)} =\sum_{q=0}^{\infty}Y_q^{(g)} (K^i_{(g)})_{qp},
\ee
where $K^i_{(g)}$ on the right-hand side denote the following infinite-dimensional matrices: 
{\small
\begin{align}
&K^1_{(g)}=-\frac{1}{2}\begin{pmatrix}
0 & \sqrt{2g} & 0 & 0 & 0  \\
\sqrt{2g} & 0 & \sqrt{2(2g+1)} & 0 & 0  \\
0 & \sqrt{2(2g+1)} & 0 & \sqrt{3(2g+2)} & 0 \\
0 & 0 & \sqrt{3(2g+2)} & 0 & \ddots \\
0 & 0 & 0 & \ddots & \ddots  
\end{pmatrix}, \nn\\
&K^2_{(g)}=i\frac{1}{2}\begin{pmatrix}
0 & -\sqrt{2g} & 0 & 0 & 0  \\
\sqrt{2g} & 0 & -\sqrt{2(2g+1)} & 0 & 0  \\
0 & \sqrt{2(2g+1)} & 0 & -\sqrt{3(2g+2)} & 0  \\
0 & 0 & \sqrt{3(2g+2)} & 0 & \ddots  \\
0 & 0 & 0 & \ddots & \ddots  
\end{pmatrix}, \nn\\
&K^3_{(g)}=\begin{pmatrix}
g & 0 & 0 & 0 & 0 & 0\\
0 & g+1 & 0 & 0 & 0 & 0 \\
0 & 0 & g+2 & 0 & 0 & 0 \\
0 & 0 & 0 & g+3 & 0 & 0 \\
0 & 0 & 0 & 0 & g+4 & \ddots \\
0 & 0 & 0 & 0 & \ddots & \ddots 
\end{pmatrix}. \label{gkmatexpl}
\end{align}
}These matrices are obtained from (\ref{ladderinfk}) through (\ref{defladdersu11}) for $k=g$. 
In the LLL, as the eigenstates are homogeneous functions of the components of the noncompact Hopf spinor, 
the $SU(1,1)$ operators are effectively represented by the following spinor-derivative operators: 
\be
K^i=-\frac{1}{2}\psi^t (\tau^i)^t\frac{\partial}{\partial \psi}, \label{repkseffe}
\ee
or 
\be
K_+=v\frac{\partial}{\partial u} ,~~~K_-=-u\frac{\partial}{\partial v} , ~~~K^3=-\frac{1}{2}(u\frac{\partial}{\partial u} -v\frac{\partial}{\partial v}). \label{effecspiks}
\ee  
The operators (\ref{repkseffe}) obviously satisfy the $SU(1,1)$ algebra (\ref{su11albasic}).   
One can readily verify that (\ref{effecspiks}) satisfy the relation (\ref{formulaladder}) for the LLL eigenstates (\ref{lllonepawa}).
From (\ref{repkseffe}), the $SU(1,1)$ Casimir is represented as 
\be
\eta_{ij}K^iK^j=K(K-1)
\ee
with 
\be
K=-\frac{1}{2}\psi^t \frac{\partial}{\partial \psi}. 
\ee
The eigenvalues of $K$ for the LLL eigenstates (\ref{lllonepawa}) denote the monopole charge  $K=g$, and so $K$ is interpreted as the monopole charge operator.

\section{Hyperbolic Quantum Hall Liquid}\label{sec:hyperqhe}

In this section, we formulate the quantum Hall liquid on the hyperboloid.

\subsection{Hyperbolic many-body wavefunctions}

\begin{figure}[tbph]
\center
\includegraphics*[width=90mm]{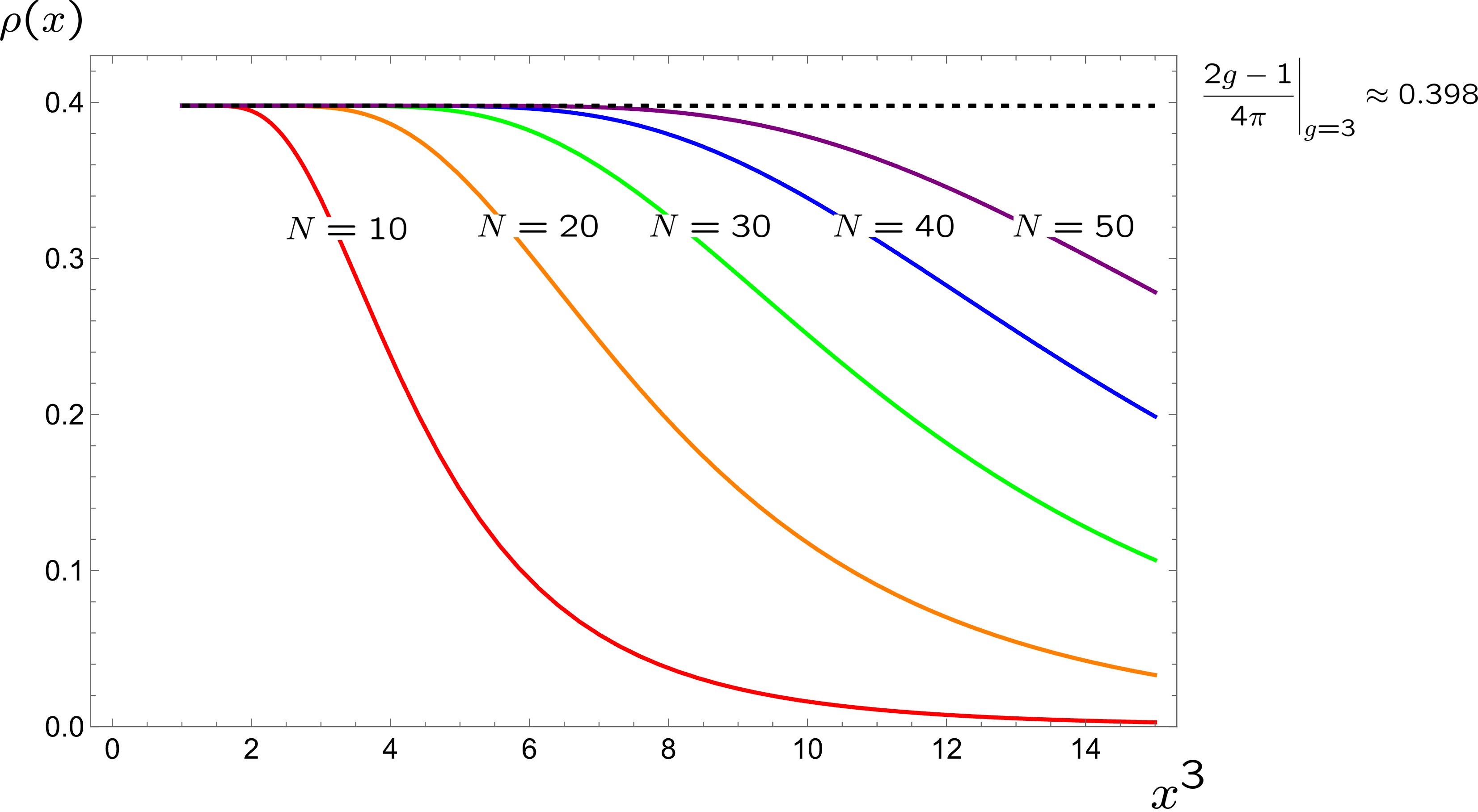}
\caption{The density profile  of the  Slater determinant (\ref{particleden}) for $g=3$ on the upper-sheet hyperboloid ($x^3\ge 1$). As $N$ increases, the bulk region with constant density   $\frac{2g-1}{4\pi}$ increases.   }
\label{densitys.fig}
\end{figure}

For $N$ particles, we fill the hyperbolic Landau orbits in order of increasing magnetic quantum number, $k_3=g, g+1, \cdots, g+N-1$ 
 (Fig.\ref{fillh2.fig}). We first note that (\ref{lllonprop}) can be rewritten  as  
\be
\phi_p(x) =u^{-2g-p}v^{p}= u^{m_1} v^{m_2}\cdot u^{-(2g+N-1)} 
\ee
where $0~\le m_1:=N-1-p$  and $m_2:=p ~\le N-1$ satisfying   
 $m_1+m_2=N-1$. 
 Therefore, except for the overall factor $u^{-(2g+N-1)}$,  the $\phi_p$ is a homogeneous polynomial of $u$ and $v$ with degree $N-1$.  
Then, the corresponding Slater determinant  is obtained as\footnote{In the spherical geometry \cite{Haldane-1983}, the Slater determinant is given by   
\begin{align}
\Phi_{S^2}&=\prod_{a<b=1}^N (u_a v_b-v_a u_b)=\prod_{a<b=1}^N (\frac{v_b}{u_b}-\frac{v_a}{u_a}) \cdot (\prod_{a=1}^N u_a)^{N-1} \nn\\
&=\prod_{a<b=1}^N (\frac{v_b}{u_b}-\frac{v_a}{u_a}) \cdot (\prod_{a=1}^N u_a)^{2g}, \label{sphesla}
\end{align}
where $u=\cos(\frac{\theta}{2})$ and $v=\sin(\frac{\theta}{2})e^{i\phi}$ and  we used the relation $2g+1=N$ for the spherical LLL. Apparent analogies can be found between (\ref{sphesla}) and  (\ref{hypersla}). }
\begin{align}
&\Phi_{H^2}(x_1, x_2, \cdots, x_N) \nn\\
&~~=\epsilon_{a_1, a_2, \cdots a_N}\phi_0(x_{a_1})  \phi_1(x_{a_2})  \cdots \phi_{N-1}(x_{a_N})\nn\\
&~~= \prod_{a<b =1}^N (u_av_b-v_au_b)\cdot \biggl(\prod_{a=1}^N {u_a}\biggr)^{-(2g+N-1)}\nn\\
&~~= \prod_{a<b=1}^N (\frac{v_b}{u_b}-\frac{v_a}{u_a}) \cdot (\prod_{a=1}^N u_a)^{-2g}.  \label{hypersla}
\end{align}
With $\phi_p$ replaced by  $Y^{(g)}_p$ in (\ref{hypersla}), the particle density can be  evaluated as 
\begin{align}
&\rho_N(x) \nn\\
&=\frac{1}{(N-1)!} \int \prod_{a=2}^N d\tau_a d\phi_a \sinh\tau_a ~|{\Phi}_{H^2}(x, x_2, \cdots, x_N) |^2 \nn\\
&=\sum_{p=0}^{N-1}|Y_p^{(g)}(x)|^2 =\frac{2g-1}{4\pi}I_{\frac{2}{x^3+1}}(2g, N), \label{particleden}
\end{align}
where $I_z(a,b):=B_z(a,b)/B(a,b)$ denotes the regularized incomplete beta function. See Fig.\ref{densitys.fig} for the behavior of the density profile. 
In particular, the particle density for the  filled LLL is 
\be
\rho_{N\rightarrow \infty}(x) =\frac{g}{2\pi}-\frac{1}{4\pi}. 
\ee
Together with the planar $(R=0)$ and the spherical $(R=+2)$ case, the density for the  filled LLL is expressed as 
\be
\rho_{\text{filled}} =\frac{g}{2\pi} +\frac{R}{8\pi}. 
\ee
The second term on the right-hand side reflects the curvature dependence, which stems from the Wen–Zee coupling between the Landau orbit angular momentum and the curvature of the basemanifold \cite{Can:2014awa, Can:2014ota}. 

The hyperbolic Laughlin-Haldane wavefunction for the filling fraction $\nu=1/m$ is constructed as 
\begin{align}
&\Psi^{(m)}_{\text{h-LH}}(x_1, x_2, \cdots, x_N) =\Phi_{H^2}(x_1, x_2, \cdots, x_N)^{m}\nn\\
&~~~= \prod_{a<b =1}^N (u_av_b-v_a u_b)^m \cdot \biggl(\prod_{a=1}^N {u_a}\biggr)^{-2g-m(N-1)}\nn\\
&~~= \prod_{a<b=1}^N (\frac{v_b}{u_b}-\frac{v_a}{u_a})^m \cdot e^{-2g\sum_{a=1}^N \ln u_a}, \label{hyperboliclaugh}
\end{align}
where we replaced $mg$ with $g$, because the Laughlin-Haldane wavefunction describes a system whose magnetic field  is $m$ times as strong as in the original system. 
 Here,  $m$ is taken to be an odd integer to ensure the Fermi statistics.  
The ${\Psi}^{(m)}_{\text{h-LH}}$ is invariant only under the $U(1)$ rotation about the $x^3$-axis rather than the full $SU(1,1)$ symmetry of the hyperboloid. The first correlation term (the Jastrow factor) is obviously invariant under the $SU(1,1)$ rotation generated by $K^i$ (\ref{effecspiks}), however the second term does not respect the $SU(1,1)$ symmetry except for the $K^3$ rotation (up to phase). This property is  similar to that of the planar case, where  the Laughlin wavefunction is invariant under rotation but not  translationally invariant. In the spherical case, the $N$ electrons can be uniformly distributed over a finite number of Landau orbits, whereas in the planar and the hyperbolic cases, the dimension of the Landau level Hilbert space is infinite and the finite number of electrons simply cannot uniformly occupy an  infinite number of the LLL orbits. Therefore, the planar and hyperbolic Laughlin(-Haldane) functions do not respect the whole symmetries of the basemanifolds. 

Using the stereographic coordinate on the Poincar\'e disc (Fig.\ref{h2.fig})
\be
z:=\frac{v}{u}=\tanh(\frac{\tau}{2} )e^{i\phi} ~~~~(0\le |z|< 1),
\ee
the hyperbolic Laughlin-Haldane function (\ref{hyperboliclaugh})  is  represented as 
\be
\Psi^{(m)}_{\text{h-LH}} =\prod_{a<b=1}^N (z_a-z_b)^m \cdot e^{g\sum_{a=1}^N \ln (1-|z_a|^2)}. \label{sterehyperlau}
\ee
Meanwhile, the original Laughlin-Haldane function on a sphere  is  
\be
\Psi^{(m)}_{\text{LH}} 
=\prod_{a<b=1}^N(z_a-z_b)^m \cdot  e^{-g\sum_{a=1}^N \ln (1+|z_a|^2)}, \label{lhz}
\ee
where $z:=
\tan(\frac{\theta}{2})e^{i\phi}$ $(0\le |z| < \infty)$. 
One may find  obvious analogies between (\ref{sterehyperlau}) and (\ref{lhz}), and   
in the planar limit $|z_a|<\!<1$, both  of them  reduce to the Laughlin wavefunction: 
\be
\Psi_{\text{Llin}}^{(m)} =\prod_{a<b=1}^N (z_a-z_b)^m \cdot e^{-B\sum_{a=1}^N |z_a|^2}. 
\ee
with $B=g$.\footnote{These results  can also be obtained from the general K\"ahler potential construction of the Laughlin wavefunction \cite{Can:2014ota, Can:2014awa}. In particular, (\ref{sterehyperlau}) is realized for the Poincar\'e disc with K\"ahler  potential $K=-4\ln (1-|z|^2)$.}

The Moore-Read Pfaffian wavefunction \cite{Moore:1991ks} on the hyperboloid is also readily constructed as 
\be
\Psi_{\text{MR}}^{(m)} =\text{Pf}(\frac{1}{u_av_b-v_au_b}) \cdot \Psi^{(m)}_{\text{h-LH}}. \label{MRfun}
\ee
Note that $\Psi^{(m)}_{\rm MR}$ is the eigenstate of the monopole charge operator with 
$K=g+1/2$, implying that the $\Psi_{\text{MR}}^{(m)} $ is the LLL eigenstate of the monopole charge $g+1/2$ rather than $g$.\footnote{The Moore-Read function 
(\ref{MRfun}) can be expressed as 
\be 
\Psi_{\text{MR}}^{(m)}=\text{Pf}\biggl(\frac{1}{z_a-z_b}\biggr) \prod_{a<b=1}^N (z_a-z_b)^m \cdot e^{{(g+\frac{1}{2})}\sum_{a=1}^N\ln(1-|z_a|^2)}.
\ee
}  
In the planar Moore-Read state, the Pfaffian factor respects the symmetries of the plane, so we adopted the $SU(1,1)$ invariant  Pfaffian factor for the Moore-Read state on $H^2$. By replacing the $SU(1,1)$ Jastrow factor in (\ref{hyperboliclaugh})  with  its  $OSp(1|2)$ invariant counterpart, we can construct a supersymmetric  hyperbolic Laughlin-Haldane wavefunction:
\be
\Psi_{\text{SUSY}}^{(m)} =\prod_{a<b =1}^N (u_av_b-v_a u_b-\eta_a\eta_b)^m \cdot \biggl(\prod_{a=1}^N {u_a}\biggr)^{-2g-m(N-1)}, \label{hypersupherlh}
\ee
where $\eta$s denote  Grassmann-odd variables \cite{Hasebe-2008-1}. The supersymmetric wavefunction can be expressed as 
\begin{align}
\Psi_{\text{SUSY}}^{(m)}& =\exp\biggl(-m\sum_{a<b=1}^N\frac{\eta_a\eta_b}{u_a v_b-v_a u_b}\biggr)\cdot \Psi_{\text{h-LH}}^{(m) } \nn\\
& =\Psi_{\text{h-LH}}^{(m) }-m\biggl(\sum_{a<b=1}^N\frac{\eta_a\eta_b}{u_a v_b-v_a u_b}\biggr)\cdot \Psi_{\text{h-LH}}^{(m) }\nn\\
&~+\frac{1}{2}m^2\biggl(\sum_{a<b=1}^N\frac{\eta_a\eta_b}{u_a v_b-v_a u_b}\biggr)^2\cdot \Psi_{\text{h-LH}}^{(m) }\nn\\
&~+\cdots +\eta_1\eta_2\cdots\eta_N(-m)^{\frac{N}{2}}~\Psi_{\text{MR}}^{(m)}.
\end{align}
(Here, $N$ is assumed to be an even integer.) 
The hyperbolic Laughlin-Haldane function (\ref{hyperboliclaugh}) and the Moore-Read state (\ref{MRfun})  appear as the first and last terms of the expansion.\footnote{This is a hyperbolic counterpart of the spherical case \cite{Hasebe-2005-1, Hasebe-2008-2}.}   Note  that the former is fermionic while the latter is bosonic  (for odd $m$), since the Pfaffian factor is antisymmetric.

\subsection{Pseudopotential Hamiltonian}

The decomposition of the tensor product of  $SU(1,1)$ discrete series is given by \cite{VilenkinKlimyk1991}
\be
k \otimes k =\bigoplus_{n=0}^{\infty} (2k+n). 
\ee
In particular, for the LLL  ($k=g$),  
\be
g\otimes g =\bigoplus_{\Delta K=0}^{\infty}K,~~~~ K=2g+\Delta K, 
\ee
where $K$ and $\Delta K$ denote  two-body $SU(1,1)$ angular momentum  and the ``relative angular momentum'', respectively.\footnote{In the LLL of the spherical system \cite{Haldane-1983}, the total angular momentum $J_{12}$ and the relative angular momentum $\Delta J$ are given by   
$J+\Delta J=2g$ $(\Delta J=0,1,2,\cdots, 2g)$. 
}
 The Jastrow factor of (\ref{hyperboliclaugh}) implies that  the hyperbolic Laughlin-Haldane wavefunction does not contain relative $SU(1,1)$ angular momenta smaller than $m$. Consequently,  $\Psi^{(m)}_{\text{h-LH}}$ is an exact zero-energy ground state of the parent Hamiltonian constructed from  projection operators onto sectors  
 with  $SU(1,1)$ angular momentum 
 $K< 2g+m$. Hence,      the pseudopotential Hamiltonian (for odd $m$) may be constructed as 
\be
H=\sum_{a<b=1}^N \sum_{ 2g+1\le K \le 2g+m-2  } V_{K} P_{K}(\bs{K}_a+ \bs{K}_b)~~(V_{K} > 0),
\ee
where the sum over $K$ includes $K=2g+1, 2g+3, \cdots, 2g+m-4, 2g+m-2$ and 
\begin{align}
P_K&=\prod_{K'\neq K ~(2g \le K')} \frac{ \eta_{ij}(K^i_a+K_b^i)(K^j_a +K^j_b)- K'(K'-1)}{K(K-1)-K'(K'-1)}\nn\\
&=\prod_{K'\neq K ~(2g \le K')} \frac{ 2\eta_{ij}K^i_a K_b^j+2g(g-1)- K'(K'-1)}{K(K-1)-K'(K'-1)}, \label{projeck}
\end{align}
which is the projection operator onto the subspace with a given $K$. Since the product extends over infinitely many values of $K'~(\ge 2g)$, (\ref{projeck})  is regarded as a formal expression.  
Unlike the spherical case \cite{Haldane-1983}, the hyperbolic Laughlin-Haldane wavefunction is not the unique zero-energy  eigenstate of the pseudopotential Hamiltonian, since its product
with any symmetric polynomial of $z_a=v_a/u_a$ also yields  a  zero-energy state. This is the same  situation of the planar Laughlin wavefunction  case. The hyperbolic Laughlin-Haldane wavefunction is the unique zero-energy eigenstate with the $\it{lowest}$ $K^3$ eigenvalue,
\be
K^3 = Ng+m\frac{N(N-1)}{2}. \label{kmin} 
\ee
Since $\Psi_{\text{h-LH}}^{(m)}$ (\ref{hyperboliclaugh}) consists of the $(\phi_p)^m$ 
with  $K^3=g+mp$, 
 $\Psi_{\text{h-LH}}^{(m)}$  carries  $K^3=\sum_{p=0}^{N-1}(g+mp)=gN+m\frac{(N-1)N}{2}$ (\ref{kmin}).

\subsection{Excitations}

Let us consider a constant noncompact Hopf spinor  $(\alpha, \beta)^t$:  
\be
|\alpha|^2-|\beta|^2=1, 
\ee
and the corresponding point on $H^2$  as 
\be
\Omega^i=\begin{pmatrix}
\alpha \\
\beta
\end{pmatrix}^{\dagger}\kappa \tau^i \begin{pmatrix}
\alpha\\
\beta
\end{pmatrix},
\ee
which satisfies  
$\eta_{ij}\Omega^i \Omega^j=1.$ 
As in \cite{Haldane-1983}, we can construct the quasihole  and quasiparticle operators as 
\bse
\begin{align}
&A_N(\alpha, \beta)^{\dagger}=\prod_{a=1}^N (\alpha v_a-\beta u_a), \\
&A_N(\alpha, \beta) =\prod_{a=1}^N (\alpha^*\frac{\partial}{\partial v_a}+\beta^* \frac{\partial}{\partial u_a}). 
\end{align}
\ese
They satisfy 
\be
[A_N(\alpha, \beta), A_N(\alpha', \beta')^{\dagger}]\neq 0 , ~~~~[A_N(\alpha, \beta), A_N(\alpha', \beta')]=0 . 
\ee
$A_N^{\dagger}$ increases the eigenvalue of $\eta_{ij}\Omega^i K^j$ by $\frac{N}{2}$, which implies the $A_N^{\dagger}$ creates a quasihole at the point $\Omega^i$. Here, we used 
$\eta_{ij}\Omega^i \tau^{j}\begin{pmatrix}
\alpha \\
\beta
\end{pmatrix} = \begin{pmatrix}
\alpha \\
\beta
\end{pmatrix}$, and $K^i \begin{pmatrix}
u \\
v 
\end{pmatrix} = -\frac{1}{2}\tau^i \begin{pmatrix}
u \\
v
\end{pmatrix}.$ 
Thus, the 
$A_N$ and $A_N^{\dagger}$ respectively represent the quasiparticle and quasihole operators for fractional charge $\mp 1/m$ at the point $\Omega^i$ on the hyperboloid, assuming that the hyperbolic Laughlin-Haldane wavefunction realizes 
the same topological phase as the Laughlin state.   These operators on the hyperboloid have been constructed  in \cite{Hasebe-2008-1}.

\subsection{Relativistic Landau model}

Here, we extend the above formalism to the relativistic Landau model on $H^2$. We consider a spinor particle on $H^2$ in the hyperbolic monopole background. The spin connection on the hyperboloid is  
\be
\omega=-\frac{1}{2}\sigma^3 \cosh\tau d\phi. \label{omegaspin}
\ee
(See Appendix \ref{appendix:cartanqua}.)  
To be compatible with (\ref{omegaspin}), we adopt the following gauge field:   
\be
A^{\text{Sch}}=-g\cosh\tau d\phi. \label{schgenegaugef}
\ee
This choice of gauge is referred to as the Schwinger gauge. The gauge fields in the Dirac gauge (\ref{genegaugef}) and the Schwinger gauge (\ref{schgenegaugef}) are simply related as 
\be
A=e^{-ig \phi} (A^{\text{Sch}}-i d) e^{ig\phi}.
\ee
The covariant derivatives are constructed as 
\be
-i\mathcal{D}_{\mu} = -i\partial_{\mu} +\omega_{\mu}\otimes 1 +1\otimes A^{\text{Sch}}_{\mu} =-i\partial_{\mu}+\mathcal{A}_{\mu}, \label{mathdaldmu}
\ee
where 
\be
\mathcal{A}_{\tau}=0, ~~~\mathcal{A}_{\phi}=-g_s\cosh \tau. 
\ee
The effective coupling constant $g_s$  includes the contribution of the spin connection:  
\be
g_s: =g+\frac{1}{2}\sigma^3=\begin{pmatrix}
g+\frac{1}{2} & 0 \\
0 & g-\frac{1}{2}
\end{pmatrix}.
\ee
Equation (\ref{mathdaldmu}) is explicitly written as 
\be
-i\mathcal{D}_{\tau} =-i\partial_{\tau}, ~~-i\mathcal{D}_{\phi} =-i\partial_{\phi}-g_s\cosh \tau . 
\ee
Thus, in the Schwinger gauge, the hyperbolic Dirac-Landau operator is given by 
\begin{align}
-i\fsl{\mathcal{D}}_{{\text{Sch}}}&:=-i\gamma^m e_m^{~~\mu}\mathcal{D}_{\mu} \nn\\
&=-i\sigma^1(\partial_{\tau}+\frac{1}{2}\coth \tau) -i\frac{1}{\sinh \tau }\sigma^2(\partial_{\phi}-ig\cosh \tau ),  \label{expdilac}
\end{align}
where $e_m^{~~\mu}$ are the zweibein of the hyperboloid  (\ref{inversezweibein}). 

Now we return to  the Dirac gauge. Using the gauge transformation,  we obtain the Dirac-Landau operator in the Dirac gauge:\footnote{Equation (\ref{diralagau}) exactly coincides with the Dirac operator derived  in 
\cite{Adachi-Ishiki-Matsumoto-Saito-2020}. The off-diagonal components of the Dirac operator, $D^{\pm}$, in that paper  correspond to the edth operators as    $D^{\pm}|_{N=2g}=i\sqrt{2}~\eth_{\mp}^{(g\pm \frac{1}{2})}$. 
} 
\be
-i\fsl{\mathcal{D}}=e^{-ig_s\phi}(-i\fsl{\mathcal{D}}_{\text{Sch}} ) e^{ig_s\phi}=-i\begin{pmatrix}
0 & \eth_{+}^{(g-\frac{1}{2})} \\
\eth_-^{(g+\frac{1}{2})} & 0 
\end{pmatrix}. \label{diralagau}
\ee
Meanwhile, the corresponding $SU(1,1)$ operators are constructed as 
\be
\mathcal{K}^i =K^i|_{g\rightarrow g_s}=i\epsilon^{ijk}x_j\frac{\partial}{\partial x^k}+g_s\frac{1}{x^3+r} (x^i+\eta^{i3}r). \label{spinsu11gen}
\ee
 which satisfy  
\be
\eta_{ij}{\mathcal{K}}^i{\mathcal{K}}^j=k(k-1), \label{kcalk}
\ee
where 
\be
k=g+\frac{1}{2}-N ~~~~(N=0, 1, 2, 3, \cdots < g). \label{gsmaller}
\ee
Due to the existence of the spin connection, the relation between $k$ and $g$ (\ref{nrkdef}) is changed as $g~\rightarrow ~g+\frac{1}{2}$.  Consequently, the restriction of $N$ is also modified from $N < g-\frac{1}{2}$ (\ref{hyperlldiscr}) to $N < g$ (\ref{gsmaller}).  
$\fsl{\mathcal{D}}$  commutes  with ${\mathcal{K}}^i$ and anticommutes with $\sigma^3$: 
\be
[\fsl{\mathcal{D}}, {\mathcal{K}}^i]=0,~~~~\{\fsl{\mathcal{D}}, \sigma^3\}=0. \label{symlandir}
\ee
The first equation of (\ref{symlandir}) indicates that the system respects the $SU(1,1)$ symmetry in the relativistic case as well. The second equation in (\ref{symlandir}) expresses  chiral symmetry, which ensures a symmetric spectrum for the positive and negative LLs with respect to  zero-energy.   
The square of the Dirac-Landau operator (\ref{diralagau}) is given by  
\be
(-i\fsl{\mathcal{D}})^2 
=-\eta_{ij}{\mathcal{K}^i} \mathcal{K}^j-\frac{1}{4}+g^2 . \label{mathdopsq}
\ee
From (\ref{mathdopsq}) and (\ref{kcalk}), the eigenvalues of $(-i\fsl{\mathcal{D}})^2$ are readily obtained as 
$N(2g-N)$ 
and hence, the eigenvalues of $-i\fsl{\mathcal{D}}$ are 
\be
\pm \lambda_N=\pm \sqrt{N(2g-N)}. 
\ee
Since the off-diagonal components of the Dirac-Landau operator are given by the edth operators, it is easy to derive the relativistic LL eigenstates.   
The zeroth LL eigenstates $(N=0)$ with $k^3=g+\frac{1}{2}+p$ are given by   
\be
\psi^{(g)}_{\lambda_{N=0}(=0), p}(\tau, \phi)=
\begin{pmatrix}
{Y}^{(g+\frac{1}{2})}_{p}(\tau, \phi)
\\
0
\end{pmatrix}. \label{zerollei}
\ee 
Then, the hyperbolic Laughlin-Haldane many-body wavefunction for the zeroth LL is obtained from  (\ref{hyperboliclaugh}) by replacing $g$ with $g+\frac{1}{2}$. 
Similarly, for other  LLs, $\pm \lambda_N$ $(N=1,2,\cdots)$, the  LL eigenstates  with $k^3=g+\frac{1}{2}-N+p$ are obtained as 
\be
\psi^{(g)}_{\pm \lambda_{N}(\neq 0), p}(\tau, \phi)=\frac{1}{\sqrt{2}}\begin{pmatrix}
{Y}^{(g+\frac{1}{2})}_{N, p}(\tau, \phi)\\
\mp i {Y}^{(g-\frac{1}{2})}_{N-1, p}(\tau, \phi)
\end{pmatrix}. 
\ee 
Here, ${Y}^{(g)}_{N, p}(\tau, \phi)$ denotes the Nth LL eigenstate with $k^3=g-N+p$ of the non-relativistic Landau model.

\section{Hyperbolic lowest Landau level geometry}\label{sec:hyperqeo}

We investigate the LLL geometry from the perspectives of both quantum geometry and noncommutative geometry.

\subsection{Hyperbolic quantum geometry}


Rescaling  the LLL eigenstates yields  the components of the Perelomov pseudo-coherent state \cite{Perelomov:1971bd, Perelomov:1986tf}: 
\be
{\varphi}_{p}^{(g)}:=\sqrt{\frac{4\pi}{2g-1}} ~{Y_{p}^{(g)}}=(-1)^p\sqrt{\begin{pmatrix}
2g-1+p\\
p
\end{pmatrix}}u^{-2g-p}v^{p}. \label{psierlphi}
\ee
The pseudo-coherent state  satisfies the normalization condition:  
\be
\sum_{p=0}^{\infty}{{\varphi}^{(g)}_{p}}^*{\varphi}_{p}^{(g)}=1. \label{infinistano}
\ee
Note the formal resemblance between (\ref{psierlphi}) and  (\ref{psipdef}). 
The Perelomov pseudocoherent state satisfies\footnote{Equation (\ref{infcohpse}) implies the noncompact Hopf map about $\varphi^{(g)}_p$:  
\be
\sum_{p, q=0}^{\infty} {\varphi^{(g)}_p}^*(K^i_{(g)})_{q p} \varphi^{(g)}_{q} =g x^i. 
\ee
} 
\be
\eta_{ij}x^i\sum_{q=0}^{\infty} (K^j_{(g)})_{qp}\varphi_q^{(g)} =g \varphi_p^{(g)},  \label{infcohpse}
\ee
and realizes an infinite-dimensional  pseudospin coherent state on a Bloch hyperboloid.  
Therefore, it is expected that the Perelomov pseudocoherent state also describes the geometry 
of the Bloch hyperboloid. 
Indeed, we obtain the corresponding Berry connection and the  quantum geometric tensor as 
\begin{subequations}
\begin{align}
A&=i\sum_{p=0}^{\infty} {{\varphi}_{p}^{(g)}}^* d{\varphi}^{(g)}_{p}=-g(\cosh\tau -1)d\phi, \\
\chi_{\mu\nu} &=\sum_{p=0}^{\infty}(\partial_{\mu}{{\varphi}^{(g)}_{p}}^*-iA_{\mu}{{\varphi}^{(g)}_{p}}^*) (\partial_{\nu}{\varphi}_{p}^{(g)}+iA_{\nu}{\varphi}_{p}^{(g)}) \nn\\
&=\sum_{p=0}^{\infty}{(\partial_{\mu}{\varphi}^{(g)}_{p})}^* (\partial_{\nu}{\varphi}_{p}^{(g)})-A_{\mu}A_{\nu}, \label{geotensvphi}
\end{align}
\end{subequations}
from the standard formula  \cite{Provost:1980nc}. 
Then, the metric and the field strength  are 
\begin{align}
&g_{\mu\nu}=\frac{1}{2}(\chi_{\mu\nu}+\chi_{\nu\mu})
=
\frac{g}{2}~\text{diag}(1, \sinh^2\tau), \nn\\
&F_{\mu\nu} =-i(\chi_{\mu\nu}-\chi_{\nu\mu})=g\sinh \tau ~\epsilon_{\mu\nu}. \label{quantumcurv}
\end{align}
These results exactly reproduce the Berry connection (\ref{genegaugef}) and  quantum geometry  (\ref{nonhermigengf}) obtained from the nonunitary representation. 
This demonstrates that the nonunitary representation in
Sec.\ref{sec:nchopfqgt} and the present unitary representation
encode the same geometry of the Bloch hyperboloid.

\subsection{Hyperbolic noncommutative geometry}\label{subsec:hyperncg}

In the LLL limit $\Lambda^i\rightarrow 0$,  we can identify $x^i$ as $\frac{1}{g}K^i$ from (\ref{lambl})  \cite{Hasebe-2008-1}. 
Since  $K^i$ are effectively represented by the spinor-derivative operators (\ref{repkseffe}) in the LLL, $x^i$ may be given by  
\be
X^i =-\frac{1}{2g}\psi^t (\tau^i)^t \frac{\partial}{\partial \psi}. \label{xasspinorder}
\ee
We first reproduce this result from the Lagrange formalism:   
\begin{align}
L&=-\frac{M}{2}\eta_{ij}\dot{x}^i\dot{x}^j -A_i \dot{x}^i\nn\\
&=\frac{M}{2}(\dot{\tau}^2+\sinh^2\tau~ \dot{\phi}^2 ) +g(\cosh\tau-1)\dot{\phi}. 
\end{align}
In the LLL, the kinetic term of the Lagrangian is quenched and the Lagrangian reduces to 
\be
L_{\text{LLL}}=-A_i\frac{dx^i}{dt}=2gi \psi^{\dagger}\kappa \dot{\psi}.  
\ee
The canonical conjugate of $\psi_{\alpha}$ is 
$\pi_{\alpha} =\frac{\partial L_{\text{LLL}}}{\partial \dot{\psi}_{\alpha}} =2gi \kappa_{\alpha\beta}\psi^{*}_{\beta}$.  
The canonical commutation relation, $[\psi_{\alpha}, \pi_{\beta}]=i\delta_{\alpha\beta}$, implies 
$\psi^*_{\alpha} ~\rightarrow~-\frac{1}{2g}\kappa_{\alpha\beta}\frac{\partial}{\partial \psi_{\beta}}$. %
Substituting this relation into the noncompact Hopf map
(\ref{expnchopf}), we obtain the operators $X^i=-\frac{1}{2g}\psi^t(\tau^i)^t
\frac{\partial}{\partial\psi}$ (\ref{xasspinorder}) within the
Lagrangian formalism. Thus,  a quantized version
of the noncompact Hopf map  essentially yields the operators $X^i$.\footnote{For the original relations between the Hopf maps and the 
fuzzy spheres, see \cite{Hasebe-2010}. }
They  satisfy the algebraic relations of the fuzzy hyperboloid:\footnote{The NC algebra (\ref{comrexs}) implies the following Hall current on a hyperboloid: 
\be
J^i=\frac{dx^i}{dt} =-i[x^i, V] = -\frac{1}{g}\epsilon^{ijk}x_j E_k, 
\ee
where 
$E_i =-\frac{\partial V}{\partial x^i}.$  
The Hall current is orthogonal to both of the electric and magnetic fields: 
\be
J^i E_i =J^i B_i=0. 
\ee
}
\bse
\begin{align}
&[X^i , X^j] =-i\frac{1}{g}\epsilon^{ijk}X_k, \label{comrexs}\\
&\eta_{ij}X^i X^j =\frac{1}{g^2} K(K-1) =1-\frac{1}{g}, \label{fuzzyrelhyp}
\end{align}\label{fuzzyrelhyps}
\ese
where 
$K=g$  was used.  
The eigenvalues of the third matrix coordinate $X^3=\frac{1}{g}K^3=1+\frac{p}{g}$ correspond to the peaks of the probability density of the LLL eigenstates 
(recall the discussion above Eq.(\ref{defladdersu11})).  The present operator construction of $X^i$ is intimately related to the Schwinger boson construction of the fuzzy hyperboloid \cite{Hasebe:2012mz},  where  $n$ in that paper is identified with $n=2g-1=1,2,3,\cdots$. 

However, there is a subtlety in the above discussion. It is not entirely clear whether the LLL limit simply corresponds to $\Lambda^i=0$. This is because, due to the indefinite signature of the kinetic term,  ${\Lambda_x}^2+{\Lambda_y}^2-{\Lambda_z}^2$,  the vanishing of the kinetic term need not entail that  each $\Lambda_i$ vanishes. A precise characterization of the hyperbolic LLL geometry is provided by the quantum matrix geometry approach.  Following the general scheme \cite{Hasebe-2023-1}, to quantize the $H^2 \simeq SU(1,1)/U(1)$, we need to consider the Landau model on  $H^2$ in the $U(1)$ monopole background. This is precisely the system considered here. We can therefore  apply the level projection method to derive quantum matrix geometry of the hyperboloid.  
The  matrix coordinates of the hyperboloid can be obtained from     
\be
(X^i)_{p q} =\int_0^{\infty} d\tau \sinh \tau \int_0^{2\pi}d\phi ~{Y_p^{(g)}}^* x^i Y_q^{(g)}. \label{formuladerx}
\ee
The Wigner-Eckart theorem implies that $X^i$ take the following form:  
\be
X^i =\alpha(g) K^i_{(g)}, 
\ee
where $\alpha(g)$ represents a common proportionality factor,   
and $K^i_{(g)}$ denote the infinite-dimensional $SU(1,1)$ matrices (\ref{gkmatexpl}).   It therefore suffices to determine the coefficient $\alpha(g)$ for the simplest case.  With $Y_{0}^{(g)} =\sqrt{\frac{(2g-1)!}{4\pi(2g-2)!}}u^{-2g}$, we  evaluate   $(X^3)_{00}$ from (\ref{formuladerx}) as  $(X^3)_{00}=\frac{g}{g-1}$, while $(K^3_{(g)})_{00} =g$ from (\ref{gkmatexpl}), leading to  $\alpha(g)=\frac{1}{g-1}$.  
Consequently,  we have
\be
X^i =\frac{1}{g-1}K_{(g)}^i. \label{quantummat}
\ee
(For the zeroth LL (\ref{zerollei}), we just replace $g$ with $g+1/2$ in the right-hand side of  (\ref{quantummat}).)    
For $g=1$, the integrals for the matrix components diverge and the matrix coordinates are not well defined. Thus, although the hyperbolic monopole harmonics exist in the case $g=1$, the matrix coordinates are defined only for $g> 1$.\footnote{For the spherical case, the matrix coordinates are given by $X_i =\frac{1}{g+1} S_i$ \cite{Hasebe-2016}.  Thus, the monopole harmonics of any monopole charge can have their matrix elements. }  
The denominator $1/g$ obtained in  (\ref{xasspinorder}) is the leading order of the precise factor  $1/(g-1)$.      
Therefore, the LLL algebras  are modified from (\ref{fuzzyrelhyps}) to   
\bse
\begin{align}
&[X^i , X^j] =-i\frac{1}{g-1}\epsilon^{ijk}X_k, \label{gcomrexs}
\\
&\eta_{ij}X^i X^j  =1+\frac{1}{g-1}. \label{comquantum}
\end{align}
\ese
 As demonstrated above, the quantum matrix geometry provides a systematic framework also for  deriving NCG of negatively curved spaces.

\section{Summary}\label{sec:sum}

We have formulated the hyperbolic QHE based on   the noncompact Hopf map. We presented  
a  geometric and group-theoretical formulation of the non-relativistic hyperbolic QHE and its  
relativistic counterpart. 
This allows us to  understand  the planar, spherical  and hyperbolic cases from a unified perspective [Table \ref{table:comparison}]. 
The hyperbolic LLL quantum geometry has also been elucidated.      
We have shown that both   the nonunitary finite-dimensional representation  and   the unitary infinite-dimensional representation of the LLL  yield the geometry of the Bloch hyperboloid. 
The matrix coordinates in the hyperbolic LLL were explicitly derived and  identified as the fuzzy hyperboloid.  This work  demonstrates the first derivation of the matrix coordinates for a negatively curved space using the framework of the quantum matrix geometry. It was also shown that the noncompact Hopf map provides a unified perspective for describing both the hyperbolic quantum geometry and  noncommutative geometry.

The present work may be  regarded as a first step toward an analytic understanding
of topological quantum liquids  on   negatively curved spaces.   
It would be interesting to numerically evaluate physical quantities associated with the hyperbolic Laughlin-Haldane wavefunction such as the density profile and static structure factor,  
 to assess how the negative curvature  affects the properties of the topological incompressible liquid. Since the perimeter of a quantum Hall liquid on a hyperboloid grows asymptotically at the same rate as its area, edge contributions may remain significant even in the thermodynamic limit.  In view of NCG,  the present LLL  matrix geometry provides a concrete and physical realization of the Berezin quantization of the Lobachevsky plane \cite{Berezin:1974du}.  In a forthcoming paper, we will report an analysis of  higher LL  matrix geometries  beyond the usual Berezin quantization.  
 This work further suggests  other  directions to be pursued.  
A natural step is to  compare  properties of the hyperbolic QH liquids with those of fractional Chern insulators on  hyperbolic lattices.   
Extension to higher dimensions is another intriguing direction. 
It would also  be  worth exploring possible applications of the fuzzy hyperboloid to numerical simulations, as fuzzy spheres have been applied to numerical simulations of critical phenomena \cite{Zhu-Han-Huffman-Hofmann-He-2022, Hu-He-Zhu-2023, He:2026ong}.

\begin{table}
\resizebox{0.57\textwidth}{!}
{
\begin{tabular}{|c|c|c|c|}\hline
        &  Plane $(E^2)$ &  Sphere $(S^2)$ & Hyperboloid  $(H^2)$   \\ \hline  
       Gaussian curvature        &  $0$     &  $+1$ & $-1$     \\ \hline  
      Hopf map    (coset)     &    ${ISO(2)/U(1)}$  & $SU(2)/U(1)$ & $SU(1,1)/U(1)$     \\ \hline  
     LLL degeneracy         &    Infinite  & Finite & Infinite     \\ \hline  
     no. of LLs          &    Infinite  & Infinite & Finite     \\ \hline  
     LLL eigenstates         &   Canonical CS  & Spin CS & Pseudospin CS     \\ \hline  
     Many-body GS       &  Laughlin    & Laughlin-Haldane & Hyperbolic L-H   \\ \hline 
      Quantum geometry        &    Phase plane  & Bloch sphere & Bloch hyperboloid     \\ \hline
     NCG        &    NC plane  & Fuzzy sphere & Fuzzy hyperboloid     \\ \hline
    \end{tabular}       
    }
\caption{ Quantum Hall liquids on the three types of 2D surfaces of constant curvature (2D space forms). Here, CS, coherent state; GS, groundstate; and L-H, Laughlin-Haldane.
}
\label{table:comparison}
\end{table}

\section*{Acknowledgments}

The author would like to thank Goro Ishiki for useful discussions. 

The figures were prepared with the assistance of ChatGPT (OpenAI). 

\appendix

\section{Cartan geometric quantities of $H^{2}$}\label{appendix:cartanqua}

The $H^2$ metric  (\ref{meth2}) can be expressed as 
\be
ds^2=e^1e^1+e^2e^2 ,
\ee
where $e^{m=1,2}$ are the zweibein of the hyperboloid: 
\be
e^1=d\tau, ~~e^2=\sinh\tau d\phi. 
\ee
From the torsion-free condition
\be
de^m+\omega^{mn}e^n=0,
\ee
the spin connection on  $H^{2}$ is derived as 
\be
\omega^{12} = -\omega^{21}=-\cosh \tau d\phi, 
\ee
With $e^m=e^m_{~\mu}dx^{\mu}$, $e^m_{~\mu}$ are given by 
\be
e^1_{~\tau}=1, ~~e^2_{~\phi}=\sinh\tau, ~~e^1_{~\phi}=e^2_{~\tau}=0. 
\ee
The components of the inverse matrix of $e^m_{~~\mu}$ are  denoted as $e_m^{~~\mu}$:  
\be
e_1^{~\tau}=1, ~~e_2^{~\phi}=\frac{1}{\sinh\tau}, ~~e_1^{~\phi}=e_2^{~\tau}=0. \label{inversezweibein}
\ee
With $SO(2)$ gamma matrices
\be
\gamma^1=\sigma^1, ~~\gamma^2=\sigma^2,  
\ee
the $SO(2)$ generator is given by  
\be
\sigma^{12} =-i\frac{1}{4}[\gamma^1, \gamma^2] =\frac{1}{2}\sigma^3,
\ee
and the spin connection matrix is constructed as 
\be
\omega=\omega_{\mu}dx^{\mu} =\omega^{12}\sigma^{12}=-\frac{1}{2}\cosh\tau~\sigma^3 d\phi, 
\ee
where 
\be
\omega_{\tau}=0,~~\omega_{\phi} =-\frac{1}{2}\cosh\tau~ \sigma^3. 
\ee

\section{$SU(1,1)$ ladder operator formulas}\label{appendix:su11laddergene}

The ladder operators act on the $D^+$-series as 
\begin{align}
&K_+|k, p\rangle =\sqrt{(p+1)(2k+p)}|k, p+1\rangle,\nn \\
&K_-|k, p\rangle =\sqrt{p(2k+p-1)}|k, p-1\rangle, \nn\\
&K_3|k, p\rangle =(k+p)|k, p\rangle. \label{formulaladder2}
\end{align}
These ladder operators are represented by the infinite-dimensional matrices: 
{\small 
\begin{align}
&K_+
=\begin{pmatrix}
0 & 0 & 0 & 0 & 0 & 0 \\
\sqrt{2k} & 0 & 0 & 0 & 0 & 0 \\
0 & \sqrt{2(2k+1)} & 0 & 0 & 0 & 0 \\
0 & 0 & \sqrt{3(2k+2)} & 0 & 0 & 0 \\
0 & 0 & 0 & \sqrt{4(2k+3)} & 0 & \ddots \\
0 & 0 & 0 & 0 & \ddots & \ddots 
\end{pmatrix}, \nn\\
&K_-=
\begin{pmatrix}
0 & \sqrt{2k} & 0 & 0 & 0 & 0 \\
0 & 0 & \sqrt{2(2k+1)} & 0 & 0 & 0 \\
0 & 0 & 0 & \sqrt{3(2k+2)} & 0 & 0 \\
0 & 0 & 0 & 0 & \sqrt{4(2k+3)} & 0 \\
0 & 0 & 0 & 0 & 0 & \ddots \\
0 & 0 & 0 & 0 & \ddots & \ddots 
\end{pmatrix}, \nn\\
&K^3=\begin{pmatrix}
k & 0 & 0 & 0 & 0 & 0\\
0 & k+1 & 0 & 0 & 0 & 0 \\
0 & 0 & k+2 & 0 & 0 & 0 \\
0 & 0 & 0 & k+3 & 0 & 0 \\
0 & 0 & 0 & 0 & k+4 & \ddots \\
0 & 0 & 0 & 0 & \ddots & \ddots 
\end{pmatrix}. \label{ladderinfk}
\end{align}
}
From (\ref{ladderinfk}), the $SU(1,1)$ Casimir is given by   
\begin{align}
\eta_{ij}K^iK^j &=-{K^1}K^1-{K^2}K^2+{K^3}K^3\nn\\
&=-\frac{1}{2}(K_+K_-+K_-K_+) +K^3K^3 \nn\\
&=k(k-1)\bs{1}_{\infty}. 
\end{align}


\hspace{1cm}

\bibliographystyle{ytamsalpha}
\bibliography{refs} 




\end{document}